\pdfoutput=1
\documentclass[10pt,conference,epsfig]{IEEEtran}
\usepackage{amsmath}
\usepackage{graphicx} 
\usepackage{epstopdf}
\usepackage{amssymb}
\usepackage{amsfonts}
\usepackage{amsthm}
\usepackage{cite}
\usepackage{bm,comment}
\usepackage{algorithm}
\usepackage{algpseudocode}

\usepackage{subeqnarray}
\usepackage{subfigure}
\usepackage{multicol}
\usepackage{multirow}
\usepackage{diagbox}
\usepackage{slashbox}
\usepackage{stfloats}
\usepackage{float}
\usepackage{color} 
\usepackage{cases}
\usepackage{setspace}

\floatname{algorithm}{Algorithm}
\usepackage{geometry}
\renewcommand{\baselinestretch}{1}
\graphicspath{{figs/}}

\begin{document}
\IEEEoverridecommandlockouts

\title{Precoding Matrix Indicator Optimization for Non-Orthogonal Beam Bases in MIMO Systems}

\author{
\IEEEauthorblockN{Boyu Ning and Emil Bj{\"o}rnson}
\IEEEauthorblockA{
Department of Communication Systems, KTH Royal Institute of Technology, Stockholm, Sweden \\
Emails: boydning@outlook.com, emilbjo@kth.se
}
}

\maketitle

\begin{abstract}
Precoding matrix indicator (PMI) feedback is essential for downlink beamforming in practical multiple-input multiple-output (MIMO) systems. PMI optimization with non-orthogonal beams remains insufficiently investigated. This paper studies a non-orthogonal extension inspired by the 3rd Generation Partnership Project (3GPP) Type II codebook. We formulate the PMI precoder design as an achievable rate maximization problem that jointly determines the beam support set and the combining matrix subject to discrete quantization and transmit power constraints, while permitting non-orthogonal beam bases. To render the problem tractable, we exploit the column space of the unconstrained capacity-optimal precoder as a reference subspace. Since this precoder is derived from the right singular vectors of the channel matrix, the PMI design is transformed into a subspace alignment problem, which is further reformulated as a multiple-measurement vector (MMV) sparse approximation problem. A standard simultaneous orthogonal matching pursuit (SOMP) algorithm is employed to determine the beam support set, and the corresponding coefficient matrix is computed from an orthonormal basis of the selected beam span. Simulation results demonstrate that the proposed PMI optimization scheme achieves significantly better performance than the conventional PMI calculation method at high signal-to-noise ratio (SNR) and at low SNR with few streams.
\end{abstract}


\section{Introduction}

Multiple-input multiple-output (MIMO) technology has become a cornerstone of modern wireless communication systems. By equipping base stations (BSs) with large antenna arrays, massive MIMO systems can significantly improve spectral efficiency, coverage, and user experience \cite{emilten,Marzetta2010TDD,vook2014mimo}. In frequency-division duplexing (FDD) systems, where uplink-downlink channel reciprocity does not hold, the typical 3rd Generation Partnership Project (3GPP) solution is that the
BS transmits channel state information reference signals (CSI-RS) to the user equipment (UE), which estimates the downlink channel and feeds back quantized channel state information (CSI)\cite{38.211}. Among the feedback parameters, the precoding matrix indicator (PMI) is particularly important when designing the precoding matrix used by the BS for downlink data transmission \cite{38.214}.

The 3GPP codebook provides a flexible framework for PMI feedback\cite{ferreira20255g}. For the Type II codebook, the precoding matrix is constructed as a linear combination of a limited number of discrete Fourier transform (DFT) beams, and the corresponding combining coefficients are quantized in both amplitude and phase\cite{ning2026precoding}. This structure uses geometry to substantially reduce the feedback overhead compared with directly feeding back the precoding matrix entries. Although beamforming codebooks have been extensively studied\cite{qi2020hierarchical, ning2024codebook, li2025codebook}, PMI optimization for non-orthogonal extensions of Type II remains largely unexplored. In practical systems, a commonly used baseline first selects the DFT beams that maximize the projected energy of the estimated channel, then performs singular value decomposition (SVD) on the effective channel formed by the selected beams, and finally quantizes the resulting coefficients according to the codebook. Although this baseline is computationally simple, its beam selection criterion is not directly aligned with the ultimate performance metric, i.e., the achievable rate. In standardized Type II feedback, beam selection is confined to a single orthogonal beam group~\cite{38.214}. The authors in \cite{zhang2022stochastic} proposed a partial permutation-matrix model and an indicator-vector model to convert the selection problem into two optimization problems, and then developed a projected gradient algorithm with local refinements. While \cite{zhang2022stochastic} adopts the achievable rate as the design objective, its objective function is not accurately formulated, and its codebook model is not fully consistent with the Type II codebook specified in the standard, which may limit the direct applicability of the resulting PMI optimization.

Motivated by the above, this paper studies PMI-based beamforming with non-orthogonal beam bases from an achievable rate perspective. We formulate achievable rate maximization for a Type II-inspired codebook that allows beam selection across oversampling groups. This gives the precoder more freedom to approximate the dominant channel subspace. The extended codebook retains a shared beam support and discrete amplitude and phase levels. Jointly choosing the beams and their quantized coefficients under the total transmit power constraint is a combinatorial problem.

To address this challenge, we exploit the structure of the unconstrained capacity-optimal precoder. For a point-to-point MIMO channel, the optimal precoder without feedback constraints is obtained from the SVD of the channel matrix and the water-filling power allocation. Its column space is exactly the dominant right singular subspace of the channel. Since the PMI precoder is a linear combination of selected DFT beams, the beam selection and coefficient design can be interpreted as finding a sparse combination of DFT beams whose spanned subspace approximates the optimal precoding subspace as closely as possible. This observation allows us to convert the original achievable rate maximization problem into a subspace alignment problem. We further reformulate the subspace alignment problem as a multiple-measurement vector (MMV) sparse approximation problem. Since all data streams share the same selected beam support, the coefficient matrix is row-sparse, which allows the beam support set to be determined jointly, e.g., via the simultaneous orthogonal matching pursuit (SOMP) algorithm. The corresponding coefficient matrix is then computed, quantized using the extended codebook, and normalized to satisfy the transmit power constraint.

\begin{figure}[t]
\centering
\includegraphics[width=3.2in]{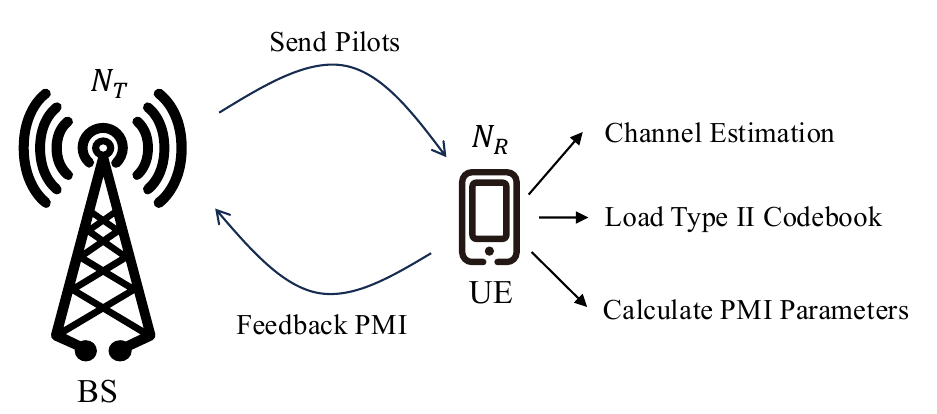}
\caption{PMI-based downlink transmission procedure in an FDD MIMO system.}\label{fig:model}
\vspace{-12pt}
\end{figure}

\section{System Model}\label{sec_model}
In an FDD MIMO system, the BS first sends pilots to the UE. Then, the UE needs to perform channel estimation, load the codebook, and then calculate the PMI parameters to feed back to the BS. Finally, the BS uses the PMI information to construct a precoding matrix to achieve downlink data transmission. This process is shown in Fig.~\ref{fig:model}.

\subsection{Downlink Transmission}

We assume that the BS, equipped with \(N_T\) transmit antennas, serves a UE equipped with \(N_R\) receive antennas. The received data signal using linear precoding at the transmitter is
\begin{equation}
\mathbf{y} = \mathbf{H}\mathbf{W}\mathbf{x} + \mathbf{n},
\label{eq:rx_signal_subband}
\end{equation}
where \(\mathbf{H}\in\mathbb{C}^{N_R\times N_T}\) is the subband channel matrix, \(\mathbf{W}\in\mathbb{C}^{N_T\times \nu}\) is the precoding matrix, \(\nu\) is the number of spatial layers/streams, \(\mathbf{x}\sim\mathcal{CN}(\mathbf{0},\mathbf{I}_{\nu})\) is the transmitted symbol vector, and \(\mathbf{n}\sim\mathcal{CN}(\mathbf{0},\sigma_n^2\mathbf{I}_{N_R})\) is the additive noise. The precoding matrix satisfies the total transmit power constraint
\begin{equation}
\operatorname{Tr}\left(\mathbf{W}^H\mathbf{W}\right)\le P,
\label{eq:power_constraint}
\end{equation}
where \(P\) is the maximum transmit power. With the assumed Gaussian signaling, the achievable rate is\cite{biglieri2007mimo}
\begin{equation}
R(\mathbf{W})
=
\log_2\det\left(
\mathbf{I}_{\nu}
+
\frac{1}{\sigma_n^2}
\mathbf{W}^H\mathbf{H}^H\mathbf{H}\mathbf{W}
\right).
\label{eq:achievable_rate}
\end{equation}

The beam bases in the 3GPP codebook are defined for half-wavelength spaced planar arrays, which are formed by the Kronecker product of two uniform linear array (ULA) bases\cite{38.214}. For ease of exposition, we adopt a ULA at the transmitter and the corresponding DFT beam basis. The proposed approach is not restricted to this setting and can be readily extended to UPAs. The oversampled DFT beam matrix is 
\begin{equation}
\mathbf{D}
=
\left[\mathbf{v}_0,\mathbf{v}_1,\dots,\mathbf{v}_{ON_T-1}\right]
\in\mathbb{C}^{N_T\times ON_T},
\label{eq:over_sampled_dft}
\end{equation}
where \(O\) is the oversampling factor and the \(m\)-th DFT beam is
\begin{equation}\label{eq:dft_beams}
\begin{aligned}
\mathbf{v}_m
&=
\frac{1}{\sqrt{N_T}}
\left[
1,
e^{j\frac{2\pi m}{ON_T}},
\dots,
e^{j\frac{2\pi m(N_T-1)}{ON_T}}
\right]^T,\\
m&=0,1,\dots,ON_T-1.
\end{aligned}
\end{equation}
The columns of \(\mathbf{D}\) is the beam dictionary from which the PMI precoder is constructed.

\subsection{Type II-Inspired Codebook Model}
In TS~38.214, Sec.~5.2.2.2.3~\cite{38.214}, the Type II codebook selects \(L\) orthogonal DFT beams from one oversampling group identified by a common offset pair \((q_1,q_2)\). In the ULA notation of \eqref{eq:dft_beams}, each selected index has the form \(m_i=q+On_i\) with the same \(q\) for all beams. Our extension lets each \(m_i\) range over the full dictionary. The feedback therefore identifies the selected dictionary indices as well as the quantized coefficients. Supports spanning multiple groups require an index mapping beyond the standardized Type II PMI. We use \(L\) coefficients per layer in a single-polarization model with a common power normalization. The standard uses \(2L\) coefficients across two polarizations, with a strongest-coefficient amplitude and phase reference and normalization for each layer. In the extended model, the \(\ell\)-th layer is precoded as
\begin{equation}
\mathbf{w}_\ell
=
\frac{1}{\sqrt{\beta}}
\sum_{i=0}^{L-1}
a_{\ell,i}
\mathbf{v}_{m_i},
\quad \ell=1,2,\dots,\nu,
\label{eq:typeII_precoder_vector}
\end{equation}
where \(\mathcal{S}=\{m_0,m_1,\dots,m_{L-1}\}\) is the selected beam index set, \(a_{\ell,i}\) is the complex combining coefficient for layer \(\ell\) and beam \(i\), and \(\beta\) is a power normalization factor. Note that \(\beta\) does not need to be computed or reported by the UE. It merely indicates that the reconstructed precoding matrix can be freely scaled to satisfy the constraint in~\eqref{eq:power_constraint}. In matrix form, the precoding matrix is
\begin{equation}
\mathbf{W}
=
\frac{1}{\sqrt{\beta}}
\mathbf{D}_{\mathcal{S}}
\mathbf{A}_{\mathcal{S}},
\label{eq:typeII_precoder_matrix}
\end{equation}
where \(\mathbf{D}_{\mathcal{S}}\in\mathbb{C}^{N_T\times L}\) contains the $L$ selected beam columns, and \(\mathbf{A}_{\mathcal{S}}\in\mathbb{C}^{L\times \nu}\) collects the coefficients for all layers. Equivalently, using the full dictionary \(\mathbf{D}\), we can write
\begin{equation}
\mathbf{W}
=
\frac{1}{\sqrt{\beta}}
\mathbf{D}\mathbf{A},
\label{eq:sparse_representation}
\end{equation}
where \(\mathbf{A}\in\mathbb{C}^{ON_T\times \nu}\) is a row-sparse matrix with only \(L\) non-zero rows. The same set of \(L\) beams is shared by all \(\nu\) layers, as in Type II.



Wideband Type II feedback uses the following factorization for each non-zero combining coefficient.
\begin{equation}
a_{\ell,i}
=
p_{\ell,i}^{(1)}
p_{\ell,i}^{(2)}
e^{j\varphi_{\ell,i}},
\label{eq:coefficient_factorization}
\end{equation}
where \(p_{\ell,i}^{(1)}\) is the wideband amplitude, \(p_{\ell,i}^{(2)}\) is the subband amplitude, and \(\varphi_{\ell,i}\) is the phase coefficient. The standardized PMI uses \(i_1\) for beam selection and wideband amplitudes and \(i_2\) for subband phases and subband amplitudes when \texttt{subbandAmplitude} is enabled~\cite{38.214,ning2026precoding}.

For our narrowband extension, we fix \(p_{\ell,i}^{(2)}=1\) and retain the Type II wideband amplitude levels and QPSK phase alphabet. Each coefficient then takes the form
\begin{equation}
a_{\ell,i}=p_{\ell,i}e^{j\varphi_{\ell,i}}.    
\end{equation}
For the considered configuration, we employ quadrature phase shift keying (QPSK) phase quantization, i.e.,
\begin{equation}
\varphi_{\ell,i}\in\left\{0,\frac{\pi}{2},\pi,\frac{3\pi}{2}\right\}.
\label{eq:phase_quantization}
\end{equation}
The amplitude is quantized with three bits and belongs to the set
\begin{equation}
p_{\ell,i}
\in
\left\{
0,
\frac{1}{8},
\frac{1}{4\sqrt{2}},
\frac{1}{4},
\frac{1}{2\sqrt{2}},
\frac{1}{2},
\frac{1}{\sqrt{2}},
1
\right\}.
\label{eq:amplitude_levels}
\end{equation}
The zero amplitude allows a beam to be effectively deselected for a particular layer, while the common row support constraint means that the same beam set is used for all layers.

\subsection{Conventional Baseline Scheme}\label{subsec:baseline}

A commonly used baseline for PMI calculation consists of three steps: beam selection based on channel projection energy, SVD of the effective channel, and coefficient quantization.

First, the UE computes the projection of the estimated channel onto each DFT beam:
\begin{equation}
g_j
=
\left\|
\mathbf{H}\mathbf{d}_j
\right\|_F^2,
\quad j=0,1,\dots,ON_T-1,
\label{eq:projection_energy}
\end{equation}
where \(\mathbf{d}_j\) is the \(j\)-th column of \(\mathbf{D}\). The \(L\) beams with the largest projection energy are selected by
\begin{equation}
\mathcal{S}_{\mathrm{base}}
=
\arg\max_{\mathcal{S}\subset\{0,\dots,ON_T-1\},|\mathcal{S}|=L}
\sum_{j\in\mathcal{S}}
g_j.
\label{eq:baseline_beam_selection}
\end{equation}

Second, let \(\mathbf{D}_{\mathcal{S}_{\mathrm{base}}}\in\mathbb{C}^{N_T\times L}\) be the submatrix of \(\mathbf{D}\) containing the selected beams. The effective channel matrix is
\begin{equation}
\mathbf{H}_{\mathrm{eff}}
=
\mathbf{H}
\mathbf{D}_{\mathcal{S}_{\mathrm{base}}}
\in\mathbb{C}^{N_R\times L}.
\label{eq:effective_channel}
\end{equation}
The SVD of the effective channel matrix is
\begin{equation}
\mathbf{H}_{\mathrm{eff}}
=
\mathbf{U}_{\mathrm{eff}}
\boldsymbol{\Sigma}_{\mathrm{eff}}
\mathbf{V}_{\mathrm{eff}}^H,
\label{eq:svd_effective}
\end{equation}
where \(\mathbf{V}_{\mathrm{eff}}\in\mathbb{C}^{L\times L}\) contains the right singular vectors, with the columns ordered according to decreasing singular values. The unquantized coefficient matrix is then obtained by taking the first \(\nu\) columns of \(\mathbf{V}_{\mathrm{eff}}\), i.e.,
\begin{equation}
\mathbf{A}_{\mathcal{S}_{\mathrm{base}}}^{\mathrm{unq}}
=
\mathbf{V}_{\mathrm{eff}}(:,1:\nu).
\label{eq:baseline_unquantized}
\end{equation}

Third, the unquantized coefficients are quantized using the amplitude and phase alphabets defined above.
\begin{equation}
\mathbf{A}_{\mathcal{S}_{\mathrm{base}}}
=
\mathcal{Q}
\left(
\mathbf{A}_{\mathcal{S}_{\mathrm{base}}}^{\mathrm{unq}}
\right),
\label{eq:baseline_quantization}
\end{equation}
where \(\mathcal{Q}(\cdot)\) denotes the quantization operation that maps its argument to the nearest element in the amplitude set in~\eqref{eq:amplitude_levels} and the phase set in~\eqref{eq:phase_quantization}. The precoding reported by the UE does not involve power allocation. When evaluating the performance of this precoder, optimal power allocation is assumed. The final baseline precoder adopted at the BS could be
\begin{equation}\label{Wbase}
\mathbf{W}_{\mathrm{base}}
=
\frac{1}{\sqrt{\beta}}
\mathbf{D}_{\mathcal{S}_{\mathrm{base}}}
\mathbf{A}_{\mathcal{S}_{\mathrm{base}}} \mathbf{P}^{1/2},
\end{equation}
where \(\mathbf{P}\) denotes the power allocation diagonal matrix determined by BS. 

It is worth noting that the 3GPP standard does not require the BS to adopt \eqref{Wbase}, but in practice the BS usually does so because this is the only available effective information. The power allocation matrix can be customized according to either rate maximization or quality of service (QoS) requirements, i.e., delivering the required rate with minimal power. When serving multiple users, the BS can further construct a multi-user precoder by eigen zero forcing (EZF) on the single-user precoders reconstructed by the PMI\cite{ning2026precoding}. The baseline is simple and computationally efficient. However, its beam selection criterion is based on the projection energy of individual beams, which is not directly equivalent to maximizing the achievable rate. In multi-stream transmission, the selected beams must also support multiple layers with low inter-layer interference, and a purely energy-based criterion may select beams that are suboptimal from a rate perspective. This motivates the subspace alignment approach proposed in the next section.

\section{Problem Formulation}\label{sec_baseproblem}

For the extended codebook, we formulate PMI precoder design as the rate maximization problem
\begin{equation}
\begin{aligned}
\mathrm{(P1)}:\quad
\max_{\mathbf{W}}\quad
&
\log_2\det\left(
\mathbf{I}_{\nu}
+
\frac{1}{\sigma_n^2}
\mathbf{W}^H\mathbf{H}^H\mathbf{H}\mathbf{W}
\right)\\
\text{s.t.}\quad
&
\mathbf{W}\in\mathcal{W}_{\mathrm{PMI}},\\
&
\operatorname{Tr}\left(\mathbf{W}^H\mathbf{W}\right)\le P,
\end{aligned}
\label{eq:P1}
\end{equation}
where \(\mathcal{W}_{\mathrm{PMI}}\) is the extended codebook with support over the full DFT dictionary.
\begin{subequations}
\label{eq:pmi_constraints}
\begin{align}
&\mathbf{W}=\frac{1}{\sqrt{\beta}}\mathbf{D}\mathbf{A},\\
&\|\mathbf{A}\|_{0,\mathrm{row}}=L,\label{Lcons}\\
&\mathbf{A}_{i,\ell}=p_{\ell,i}e^{j\varphi_{\ell,i}},\\
&\varphi_{\ell,i}\in\left\{0,\frac{\pi}{2},\pi,\frac{3\pi}{2}\right\},\label{consd}\\
&p_{\ell,i}\in
\left\{
0,
\frac{1}{8},
\frac{1}{4\sqrt{2}},
\frac{1}{4},
\frac{1}{2\sqrt{2}},
\frac{1}{2},
\frac{1}{\sqrt{2}},
1
\right\}.\label{conse}
\end{align}
\end{subequations}
Problem \(\mathrm{(P1)}\) is a discrete combinatorial problem because of the row-sparsity constraint \eqref{Lcons} and the quantized phase \eqref{consd} and amplitude \eqref{conse} levels. The coupling between beam selection and coefficient quantization further complicates the problem.

To obtain a tractable solution, we exploit the unconstrained capacity-optimal precoder as a reference. Let the SVD of the channel be
\begin{equation}
\mathbf{H}
=
\mathbf{U}
\boldsymbol{\Sigma}
\mathbf{V}^H,
\label{eq:channel_svd}
\end{equation}
where \(\mathbf{U}\in\mathbb{C}^{N_R\times N_R}\) and \(\mathbf{V}\in\mathbb{C}^{N_T\times N_T}\) are unitary matrices, and \(\boldsymbol{\Sigma}\) is a diagonal matrix containing the singular values in non-increasing order. The unconstrained optimal precoder is
\begin{equation}
\mathbf{W}^{\star}
=
\mathbf{V}_{:,1:\nu}
\mathbf{P}_{\rm{wf}}^{1/2},
\label{eq:optimal_precoder}
\end{equation}
where \(\mathbf{P}_{\rm{wf}}\) is the water-filling power allocation matrix \cite{biglieri2007mimo}. The column space of \(\mathbf{W}^{\star}\) is exactly the dominant right singular subspace of \(\mathbf{H}\), i.e.,
\begin{equation}
\operatorname{col}\left(\mathbf{W}^{\star}\right)
=
\operatorname{span}\left(\mathbf{V}_{:,1:\nu}\right).
\label{eq:optimal_subspace}
\end{equation}
This subspace contains the directions in which the channel gains are strongest and along which the achievable rate is maximized in the absence of feedback constraints.

Since the PMI precoder has the form \(\mathbf{W}=\mathbf{D}\mathbf{A}/\sqrt{\beta}\), the key task is to select \(L\) DFT beams from \(\mathbf{D}\) such that their spanned subspace approximates the optimal subspace as closely as possible. Motivated by this observation, we set the target matrix as
\begin{equation}
\mathbf{Y}
=
\mathbf{V}_{:,1:\nu}.
\label{eq:target_matrix}
\end{equation}
Then, the PMI beam selection and coefficient design can be formulated as the following optimization problem:
\begin{equation*}
\begin{aligned}
\mathrm{(P2)}:\quad
\min_{\mathbf{A}}\quad
&
\left\|
\mathbf{Y}
-
\mathbf{D}\mathbf{A}
\right\|_F^2\\
\text{s.t.}\quad
&
\|\mathbf{A}\|_{0,\mathrm{row}}=L,\\
&
\mathbf{A}_{i,\ell}=p_{\ell,i}e^{j\varphi_{\ell,i}},\\
&
\varphi_{\ell,i}\in\left\{0,\frac{\pi}{2},\pi,\frac{3\pi}{2}\right\},\\
&
p_{\ell,i}\in
\left\{
0,
\frac{1}{8},
\frac{1}{4\sqrt{2}},
\frac{1}{4},
\frac{1}{2\sqrt{2}},
\frac{1}{2},
\frac{1}{\sqrt{2}},
1
\right\}.
\end{aligned}
\label{eq:P2}
\end{equation*}
In \(\mathrm{(P2)}\), the matrix \(\mathbf{Y}\in\mathbb{C}^{N_T\times \nu}\) has \(\nu\) columns, and the coefficient matrix \(\mathbf{A}\in\mathbb{C}^{ON_T\times \nu}\) is row-sparse. The \(\nu\) columns of \(\mathbf{Y}\) share the same row support in \(\mathbf{A}\), which is exactly the structure of an MMV problem. The row-sparsity constraint enforces that only \(L\) beams are selected, and the extended codebook shares this set across all layers.

\section{PMI Calculation}\label{sec_opt}
To solve \(\mathrm{(P2)}\), we first relax the discrete quantization constraint and solve the continuous-valued MMV problem
\begin{equation}
\begin{aligned}
\mathrm{(P3)}:\quad
\min_{\mathbf{A}}\quad
&
\left\|
\mathbf{Y}
-
\mathbf{D}\mathbf{A}
\right\|_F^2\\
\text{s.t.}\quad
&
\|\mathbf{A}\|_{0,\mathrm{row}}=L.
\end{aligned}
\label{eq:P2a}
\end{equation}
We use the solution of \(\mathrm{(P3)}\) to select the beam support. On that support, we compute continuous coefficient directions in the transmit-power metric, then quantize them using \eqref{eq:pmi_constraints}. The reconstructed precoder is normalized to satisfy the transmit power constraint.

\subsection{Beam Selection}

Problem \(\mathrm{(P3)}\) is a standard MMV sparse approximation problem. We solve it using the simultaneous orthogonal matching pursuit (SOMP) algorithm. SOMP is a natural greedy method for MMV problems because it selects one atom at each iteration based on the combined correlation across all measurement vectors, thereby enforcing a common row support. Compute the SVD of the channel \(\mathbf{H}=\mathbf{U}\boldsymbol{\Sigma}\mathbf{V}^H\) and set the target matrix as in \eqref{eq:target_matrix}.
Initialize the support set as \(\mathcal{S}_0=\emptyset\) and the residual as \(\mathbf{R}_0=\mathbf{Y}\). For \(t=1,2,\dots,L\), perform the following steps.

First, compute the correlation metric for each candidate beam \(j\notin\mathcal{S}_{t-1}\):
\begin{equation}
c_j
=
\left\|
\mathbf{d}_j^H
\mathbf{R}_{t-1}
\right\|_F^2,
\label{eq:somp_metric}
\end{equation}
where \(\mathbf{d}_j\) denotes the \(j\)-th column of \(\mathbf{D}\). This metric measures the total correlation between the candidate beam and the residual across all \(\nu\) columns of \(\mathbf{Y}\). Since the residual contains the components of the target subspace that have not yet been captured by the selected beams, a large \(c_j\) indicates that beam \(j\) is well aligned with the remaining dominant subspace.

Second, select the beam with the largest metric, i.e.,
\begin{equation}
j_t
=
\arg\max_{j\notin\mathcal{S}_{t-1}}
c_j,
\label{eq:somp_selection}
\end{equation}
and update the support set by
\begin{equation}
\mathcal{S}_t
=
\mathcal{S}_{t-1}
\cup
\{j_t\}.
\label{eq:somp_support_update}
\end{equation}

Third, compute the least-squares coefficient matrix on the current support as
\begin{equation}
\mathbf{C}_{\mathcal{S}_t}
=
\mathbf{D}_{\mathcal{S}_t}^{\dagger}
\mathbf{Y},
\label{eq:somp_ls}
\end{equation}
where \(\mathbf{D}_{\mathcal{S}_t} \in\mathbb{C}^{N_T\times t}\) is the submatrix of \(\mathbf{D}\) with columns indexed by \(\mathcal{S}_t\), and \(\dagger\) denotes the Moore-Penrose pseudoinverse.

Fourth, update the residual by
\begin{equation}
\mathbf{R}_t
=
\mathbf{Y}
-
\mathbf{D}_{\mathcal{S}_t}
\mathbf{C}_{\mathcal{S}_t}.
\label{eq:somp_residual}
\end{equation}
The residual represents the part of the target subspace that has not been approximated by the selected beams.
\subsection{Coefficient Matrix}

After \(L\) iterations, the selected DFT beams in \(\mathbf{D}_{\mathcal{S}_L}\) are linearly independent for \(L\le N_T\), since distinct nodes give a full-column-rank Vandermonde matrix. Write its thin QR factorization as \(\mathbf{D}_{\mathcal{S}_L}=\mathbf{Q}\mathbf{R}\), where \(\mathbf{Q}^H\mathbf{Q}=\mathbf{I}_L\) and \(\mathbf{R}\) is invertible. For any coefficient matrix \(\mathbf{B}\in\mathbb{C}^{L\times\nu}\), the transmit power is
\[
\|\mathbf{D}_{\mathcal{S}_L}\mathbf{B}\|_F^2
=\operatorname{Tr}\!\left(\mathbf{B}^H\mathbf{R}^H\mathbf{R}\mathbf{B}\right)
=\|\mathbf{R}\mathbf{B}\|_F^2.
\]
The Gram matrix of the selected beams is \(\mathbf{D}_{\mathcal{S}_L}^{H}\mathbf{D}_{\mathcal{S}_L}=\mathbf{R}^H\mathbf{R}\). With the change of variables \(\mathbf{X}=\mathbf{R}\mathbf{B}\), the power constraint becomes \(\|\mathbf{X}\|_F^2\le P\) and the channel output before noise is governed by \(\mathbf{H}\mathbf{D}_{\mathcal{S}_L}\mathbf{B}=\mathbf{H}\mathbf{Q}\mathbf{X}\). A direct SVD of \(\mathbf{H}\mathbf{D}_{\mathcal{S}_L}\) uses the Euclidean norm of \(\mathbf{B}\). In the power-normalized coordinates \(\mathbf{X}\), the equivalent channel is
\begin{equation}
\mathbf{H}_{\mathrm{eq}}=\mathbf{H}\mathbf{Q}\in\mathbb{C}^{N_R\times L}.
\label{eq:equivalent_channel}
\end{equation}
We compute its SVD as
\begin{equation}
\mathbf{H}_{\mathrm{eq}}
=
\mathbf{U}_{\mathrm{eq}}
\boldsymbol{\Sigma}_{\mathrm{eq}}
\mathbf{V}_{\mathrm{eq}}^{H},
\label{eq:equivalent_channel_svd}
\end{equation}
with singular values in decreasing order. For \(\nu\le L\), we map the leading right singular vectors back to the original beam coordinates:
\begin{equation}
\mathbf{A}_{\mathcal{S}_L}^{\mathrm{cont}}
=
\mathbf{R}^{-1}\mathbf{V}_{\mathrm{eq}}(:,1:\nu)
\in\mathbb{C}^{L\times \nu}.
\label{eq:coefficient_matrix}
\end{equation}
The corresponding transmit directions \(\mathbf{Q}\mathbf{V}_{\mathrm{eq}}(:,1:\nu)\) are orthonormal. For an unquantized reference on the same support, water-filling over the selected singular modes maximizes the rate subject to the total power constraint. If the selected beams are orthonormal, their Gram matrix reduces to the identity and the power metric coincides with the coefficient norm.

For the extended codebook, we map the entries of \(\mathbf{A}_{\mathcal{S}_L}^{\mathrm{cont}}\) to the nearest allowed amplitudes and phases in \eqref{eq:pmi_constraints} to obtain \(\mathbf{A}_{\mathcal{S}_L}\). The BS reconstructs the precoder in the original beam basis as
\begin{equation}
\mathbf{W}
=
\mathbf{D}_{\mathcal{S}_L}
{\mathbf{A}}_{\mathcal{S}_L},
\label{eq:somp_precoder}
\end{equation}
and scales it to meet the transmit power constraint with equality:
\begin{equation}
\mathbf{W}
\leftarrow
\sqrt{
\frac{P}{
\operatorname{Tr}\left(\mathbf{W}^H\mathbf{W}\right)
}
}
\mathbf{W}.
\label{eq:somp_power_normalization}
\end{equation}

The least-squares coefficients in \eqref{eq:somp_ls} update the SOMP residual during beam selection. Once the support is fixed, \eqref{eq:coefficient_matrix} provides the continuous coefficients for quantization. In the full-dictionary representation, we place the rows of \(\mathbf{A}_{\mathcal{S}_L}\) at their selected beam indices and set all other rows to zero. The overall procedure is summarized in Algorithm~\ref{alg:somp_pmi}.

\begin{algorithm}[t]
\caption{Algorithm for PMI Calculation}
\label{alg:somp_pmi}
\begin{algorithmic}[1]
\Require Channel matrix $\mathbf{H}$, DFT dictionary $\mathbf{D}$, number of beams $L$, number of streams $\nu$.
\State Compute SVD $\mathbf{H}=\mathbf{U}\boldsymbol{\Sigma}\mathbf{V}^H$.
\State $\mathbf{Y}\gets\mathbf{V}_{:,1:\nu}$
\State $\mathcal{S}_0\gets\emptyset$, $\mathbf{R}_0\gets\mathbf{Y}$
\For{$t=1,2,\dots,L$}
    \State $j_t\gets\arg\max_{j\notin\mathcal{S}_{t-1}}\|\mathbf{d}_j^H\mathbf{R}_{t-1}\|_F^2$
    \State $\mathcal{S}_t\gets\mathcal{S}_{t-1}\cup\{j_t\}$
    \State $\mathbf{A}_{\mathcal{S}_t}\gets\mathbf{D}_{\mathcal{S}_t}^{\dagger}\mathbf{Y}$
    \State $\mathbf{R}_t\gets\mathbf{Y}-\mathbf{D}_{\mathcal{S}_t}\mathbf{A}_{\mathcal{S}_t}$
\EndFor
\State Compute thin QR $\mathbf{D}_{\mathcal{S}_L}=\mathbf{Q}\mathbf{R}$.
\State Form $\mathbf{H}_{\mathrm{eq}}\gets\mathbf{H}\mathbf{Q}$.
\State Compute SVD $\mathbf{H}_{\mathrm{eq}}=\mathbf{U}_{\mathrm{eq}}\boldsymbol{\Sigma}_{\mathrm{eq}}\mathbf{V}_{\mathrm{eq}}^{H}$.
\State Solve $\mathbf{R}\mathbf{A}_{\mathcal{S}_L}^{\mathrm{cont}}=\mathbf{V}_{\mathrm{eq}}(:,1:\nu)$.
\State Quantize the entries of $\mathbf{A}_{\mathcal{S}_L}^{\mathrm{cont}}$ to obtain ${\mathbf{A}}_{\mathcal{S}_L}$.
\Ensure Corresponding PMI parameters.
\end{algorithmic}
\end{algorithm}

\subsection{Complexity Analysis}

Let \(N_T\), \(N_R\), \(N_d\), \(L\), and \(\nu\) denote the numbers of transmit antennas, receive antennas, DFT beams, selected beams, and transmitted streams, respectively. The overall complexity of the proposed algorithm to calculate the PMI parameters is
\begin{equation*}
\mathcal{O}\bigl(N_T N_R^2+
LN_dN_T\nu + N_TL^3 + N_TL^2 + LN_TN_R + L^2N_R
\bigr).
\end{equation*}
Here, the initial channel SVD costs \(\mathcal{O}(N_T N_R^2)\). Thin QR costs \(\mathcal{O}(N_TL^2)\), which also bounds the triangular solve cost for \(\nu\le L\le N_T\). The equivalent-channel SVD term \(L^2N_R\) assumes \(L\le N_R\). In practical systems where \(L\ll N_d\), \(L\) is comparable to \(\nu\), and \(N_R\) is not excessively large, the dominant term is
\begin{equation}
\mathcal{O}\bigl(LN_dN_T\nu\bigr),
\label{eq:complexity_dominant}
\end{equation}
which is linear in the number of dictionary beams \(N_d\), the number of selected beams \(L\), the number of transmit antennas \(N_T\), and the number of streams \(\nu\). This confirms that the proposed method is computationally efficient and suitable for practical PMI estimation in massive MIMO systems.

\subsection{Discussion}
The proposed design differs from the conventional baseline in two key aspects. First, the baseline selects beams by individual projection energy, whereas the proposed method selects beams by their ability to approximate the dominant right singular subspace of the channel. Since the achievable rate is governed by the precoding subspace and power allocation, the subspace alignment criterion is more directly tied to the ultimate performance metric. Second, the proposed method can select non-orthogonal beams from the full oversampled DFT dictionary. The QR step accounts for their transmit-power metric before coefficient quantization.

\begin{figure*}[t]
\centering
\includegraphics[width=7in]{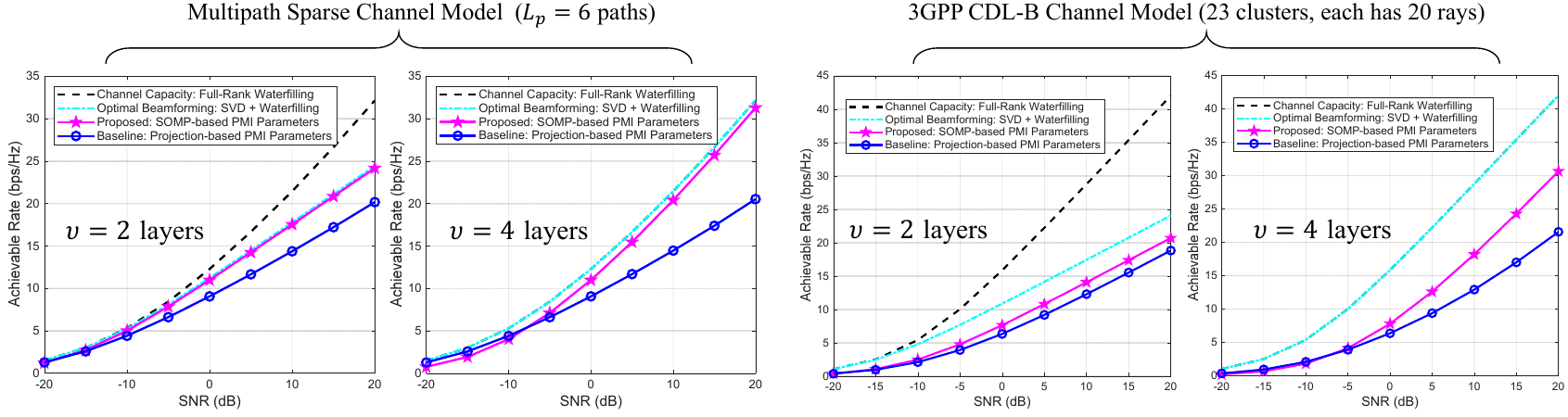}
\vspace{-2pt}
\caption{Achievable rate comparison between the proposed SOMP-based PMI optimization, the conventional projection-based PMI baseline, and the unconstrained optimal beamformer under sparse and 3GPP CDL-B channels.}\label{fig:spectral}
\vspace{-10pt}
\end{figure*}

\section{Numerical Results}\label{sec_num}

In this section, we present numerical results to evaluate the performance of the proposed PMI algorithm. We compare the proposed algorithm with the conventional projection-based PMI calculation, which serves as the baseline, and also include the unconstrained optimal beamforming and the channel capacity as upper bounds for reference. The BS is equipped with $N_T = 64$ antennas, and the UE has $N_R = 4$ antennas. The DFT codebook adopts an oversampling factor $O = 4$, yielding $256$ candidate beams. The PMI codebook selects a common set of $L = 4$ beams for all layers. Coefficients are quantized with $N_{\text{PSK}} = 4$. We evaluate the schemes under two channel models. The first is generated by a multipath sparse model with $6$ random paths, and the second follows the standard CDL-B configuration specified in 3GPP TR 38.901 Table 7.7.1-2 \cite{3GPPTR38901}, including $23$ clusters with $20$ rays per cluster, Laplacian angular spreads with a departure angular spread of $\mathrm{ASD} = 10^\circ$ and an arrival angular spread of $\mathrm{ASA} = 22^\circ$, and half-wavelength antenna spacing.

\begin{figure}[t]
\centering
\includegraphics[width=3.4in]{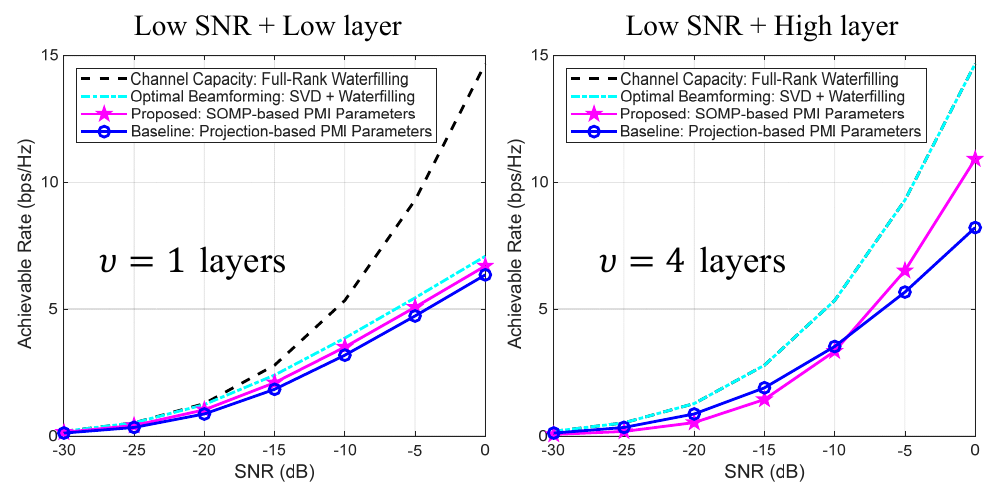}
\vspace{-5pt}
\caption{Achievable rate comparison under low-SNR conditions for one-stream and four-stream transmissions, illustrating the limitation of the proposed SOMP-based scheme in high-layer low-SNR scenarios.}
\label{fig:bar}
\vspace{-8pt}
\end{figure}

We first compare the average achievable rate of the proposed approach with that of the baselines over $K_0 = 1000$ independent channel realizations. The signal-to-noise ratio (SNR) ranges from $-20$ to $20$ dB in $5$ dB steps. The total transmit power is normalized to $P = 1$, so the noise variance is $\sigma_n^2 = 1/\text{SNR}$. All results are averaged over subcarriers with random channel realizations. The extension is evaluated for \(\nu=2,4\). The four-layer case tests the extension beyond the two-layer limit of standardized \texttt{typeII}. The proposed scheme uses Algorithm~\ref{alg:somp_pmi} to select the beams and compute their quantized coefficients, followed by the power normalization in~\eqref{eq:somp_power_normalization}. As shown in Fig.~\ref{fig:spectral}, for both two-stream and four-stream transmission schemes, the precoder constructed from the SOMP-based PMI parameters significantly outperforms the conventional PMI precoder obtained by maximum channel energy projection under the sparse channel. Moreover, its performance closely approaches that of the optimal beamformer without feedback compression loss. This is because, under sparse channels, the subspace basis approximated by SOMP closely matches the beam basis of the codebook. Under the CDL-B channel, the propagation becomes richer, which degrades the compression capability of the codebook basis. Consequently, the performance gap between the proposed scheme and the optimal beamformer becomes larger in this case, although the proposed scheme still outperforms the baseline.

From Fig.~\ref{fig:spectral}, it can also be observed that the proposed scheme does not outperform the baseline at all SNR levels. A prominent limitation of our scheme occurs in low-SNR scenarios. When the SNR is very low, only eigenvectors with sufficiently strong SNR can contribute effectively. The conventional baseline, which selects only the strongest energy beams, can therefore gain an advantage in such scenarios. Fig.~\ref{fig:bar} further characterizes the achievable rate under low SNR, ranging from $-30$ to $0$ dB in $5$ dB steps, for one-stream and four-stream transmissions. When only one stream is transmitted, the proposed SOMP-based algorithm selects the basis primarily to approximate the eigenvector with the largest energy, and its performance still exceeds that of the baseline. However, when four data streams are transmitted, the SOMP-based algorithm must jointly approximate four eigenvectors, which causes some selected beams to contribute little under high-noise conditions. Therefore, in low-SNR and high-layer transmission scenarios, adopting the conventional PMI algorithm is a better choice.

\section{Conclusion}\label{sec_conclude}

This paper studied achievable rate maximization for a Type II-inspired codebook with non-orthogonal DFT beams. We compared the extended codebook design with a conventional projection-energy baseline. By exploiting the column space of the unconstrained capacity-optimal precoder, we transformed the PMI precoder design into an MMV sparse approximation problem and solved it by a standard SOMP algorithm. The proposed method selects beams across oversampling groups and computes coefficients in the transmit-power metric before quantization and normalization. By fixing the shared support first, the method quantizes only the \(L\times\nu\) coefficients of the selected beams. Simulation results show that: (i) the proposed scheme outperforms the conventional projection-based baseline; (ii) under the sparse channel, it closely approaches the unconstrained optimal beamformer; and (iii) it is preferable mainly in high-SNR scenarios or in low-SNR scenarios with a low number of transmission layers.

\bibliographystyle{IEEEtran}
\bibliography{IEEEabrv, mybib}

\end{document}